\documentclass[aps,twocolumn,showpacs,floatfix]{revtex4}
\usepackage{dcolumn}
\usepackage{float}
\usepackage{graphicx}
\usepackage{amsmath}
\usepackage{verbatim}
\usepackage{amssymb}
\usepackage{psfrag}
\usepackage{color}
\usepackage{bm}
\usepackage{wrapfig}
\usepackage{subfigure}
\usepackage{makeidx}
\usepackage{bm}
\usepackage{epsf}
\usepackage{multirow}
\usepackage{mathrsfs}
\usepackage{braket}
\usepackage[hypertexnames=false,colorlinks,linkcolor=blue,urlcolor=blue,citecolor=blue]{hyperref}

\begin{document}
\title{Ultra-high-amplitude Akhmediev breathers induced by singular modulational instability spectrum}
\author{Yu-Hao Wang$^{1}$}
\author{Bin-Hao Wang$^{2}$}
\author{Jie Liu$^{3}$}
\author{Li-Chen Zhao$^{1,4,5,6}$}\email{zhaolichen3@nwu.edu.cn}

\address{$^{1}$School of Physics, Northwest University, Xi'an, 710127, China}
\address{$^{2}$School of Physics, Renmin University of China, Beijing, 100872, China}
\address{$^{3}$Graduate School, China Academy of Engineering Physics, 100193, Beijing, China}
\address{$^{4}$NSFC-SPTP Peng Huanwu Center for Fundamental Theory, Xi'an 710127, China}
\address{$^{5}$Shaanxi Key Laboratory for Theoretical Physics Frontiers, Xi'an 710127, China}
\address{$^{6}$Fundamental Discipline Research Center for Quantum Science and technology of Shaanxi Province, Xi'an 710127, China}

\begin{abstract}
We systematically investigate the ultra-high-amplitude fundamental Akhmediev breathers (ABs) induced by a singularity in the modulation instability spectrum of a plane wave background. In the Fokas-Lenells system, the exact breather solution and linear stability analysis yield the same critical background frequency and finite, nonzero limiting frequency for the divergence of the peak amplitude and the instability gain. At the breather peak, the Fourier spectrum is strongly asymmetric, and both the amplitude of the positive first order sideband and the background subtracted energy grow without bound in this limit. The same correspondence holds in the coupled system for equal background amplitudes and opposite carrier frequencies, with the peak amplitude of one component diverging and that of the other approaching its background value. Numerical simulations show that a weak harmonic modulation of a continuous wave input can excite high-amplitude scalar ABs. Within the instability band, the breather frequency follows the imposed modulation frequency, and the peak amplitude increases as that frequency approaches its critical value. These results suggest a route toward the possible experimental observation of ultra-high-amplitude ABs in optical fibers.
\end{abstract}

\date{\today}
\maketitle

\section{Introduction}

Optical amplification underpins long distance fiber communication~\cite{AgrawalCom2021,Keiser2021,Mollenauer1990} and high power ultrafast light sources~\cite{Diels2006,Strickland1985,Fermann2013}. In an ultrafast source, the peak power available to drive nonlinear frequency conversion depends on both the amplified pulse energy and its concentration in time~\cite{Weiner2009,Strickland1985,Travers2019,Brahms2020}. In a nonlinear optical fiber, modulation instability (MI) can concentrate power from a continuous wave into a train of short pulses by amplifying a weak periodic modulation~\cite{Hasegawa1984,Tai1986Train,Fatome2013,HasegawaBrinkman1980,Tai1986,Agrawal2019}. A fundamental Akhmediev breather (AB) describes the growth of the pulse train to maximum compression and its subsequent decay back to the continuous wave background along the fiber~\cite{Akhmediev1986,Dudley2009,Hammani2011,Dudley2014}.

For a fundamental AB in the nonlinear Schr\"odinger hierarchy, the modulation frequency determines the peak field amplitude attainable at maximum compression~\cite{Chowdury2015Breathers,Ankiewicz2016}. At fixed background amplitude, the peak increases monotonically as the modulation frequency decreases and remains below three times the background amplitude for every finite temporal period~\cite{Ankiewicz2016,Karjanto2021}. The threefold value is reached in the zero frequency limit, where the period becomes infinite and the AB approaches the fundamental Peregrine wave observed in optical fibers~\cite{Peregrine1983,Akhmediev1987,Kibler2010,Hammani2011Peregrine}.

The scalar Fokas-Lenells (FL) system is an integrable higher order extension of the scalar nonlinear Schr\"odinger equation (NLSE) that includes mixed space time and nonlinear temporal derivatives~\cite{Fokas1995,LenellsFokas2009,Lenells2009}. Its MI spectrum can exhibit divergent gain~\cite{Wen2016}. These singular points lie away from the zero frequency resonance line associated with the Peregrine limit~\cite{Wen2016,He2012,Baronio2015}, but the corresponding finite frequency singular AB limit has not been characterized. It is therefore necessary to determine whether a finite period AB can develop unbounded amplification at a finite, nonzero frequency and whether its singularity coincides with that of the MI gain. Fundamental vector Peregrine waves in the coupled Fokas-Lenells (CFL) system can exhibit fivefold peak amplitude enhancement~\cite{Chen2018}. This anomalous enhancement motivates us to determine whether finite frequency singular amplification persists under coupling and, if so, how it is distributed between components.

In this work, we establish from exact scalar FL solutions that a fundamental AB can attain unbounded peak amplification at a finite, nonzero frequency while its background amplitude remains fixed and its temporal period remains finite. We show that its peak effective energy and dominant positive first order sideband diverge and that the MI gain becomes singular at the same critical parameters. Numerical simulations demonstrate high fidelity excitation from a weak harmonic input and control of the breather period and peak amplitude through the input frequency. We further show that the same singular mechanism persists in the CFL system, where the unbounded amplification is confined to one component.

The paper is organized as follows. In Sec.~\ref{sec:scalar}, we present the exact scalar AB solutions obtained through the Darboux transformation and analyze their amplitude enhancement and phase properties. We further examine their energy evolution and Fourier spectra, then analyze the MI of the scalar FL system and establish its correspondence with the exact solutions. We also demonstrate the numerical excitation of ultra-high-amplitude fundamental scalar ABs from weak harmonic inputs. In Sec.~\ref{sec:vector}, we extend the analysis to the CFL system and examine the amplitude enhancement, phase properties and classification of vector ABs. We then analyze the corresponding MI spectrum, its relation to unbounded AB amplification, and the degeneration of ABs into periodic waves. A summary and discussion of our results are given in Sec.~\ref{conclusion}.

\section{Ultra-high-amplitude Akhmediev breathers in the Fokas-Lenells system}\label{sec:scalar}

\subsection{Unbounded amplification at a finite breather frequency}\label{soliton}

\begin{figure}[t]
	\begin{center}
		\subfigure{\includegraphics[width=\columnwidth]{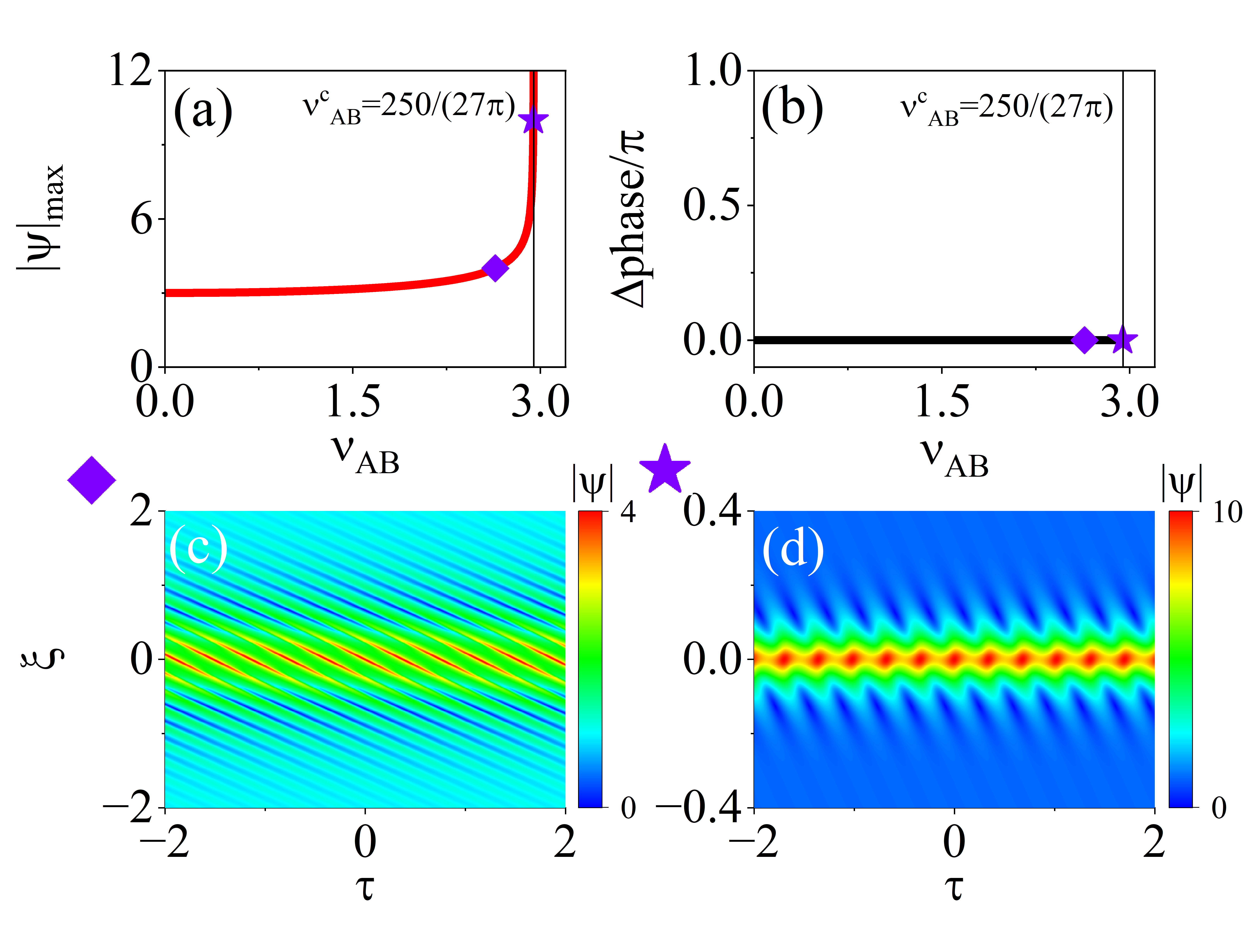}}
	\end{center}
	\caption{(a) The peak amplitude increases monotonically with the frequency $\nu_{\mathrm{AB}}$ and diverges as $\nu_{\mathrm{AB}}$ approaches $\nu_{\mathrm{AB}}^{\mathrm c}=250/(27\pi)$. No scalar AB solution exists on this background for $\nu_{\mathrm{AB}}>\nu_{\mathrm{AB}}^{\mathrm c}$. (b) The phase shift between $\xi\to-\infty$ and $\xi\to+\infty$ after removal of the plane wave background phase. The phase shift across the AB is zero for all frequencies in its existence range. (c), (d) Amplitude profiles $|\psi|$ at $\nu_{\mathrm{AB}}\simeq2.64$ and $\nu_{\mathrm{AB}}\simeq2.94$, marked in (a) and (b) by the purple diamond and star, respectively. The corresponding peak amplitudes are $4$ and $10$ times the background amplitude, giving a peak intensity $|\psi|^2$ of $100$ times the background intensity in (d). Other parameters: $\epsilon=3/10$ and $\kappa=-410/27$.
}\label{fig1}
\end{figure}

The NLSE is the standard model for optical envelope propagation~\cite{Hasegawa1973,Agrawal2019,Lenells2009}, while ultrashort pulses require temporal derivative corrections~\cite{Brabec1997,Brabec2000,Lenells2009}. An integrable model incorporating both mixed propagation time and nonlinear temporal derivatives is the FL system~\cite{Fokas1995,LenellsFokas2009,Lenells2009}:
\begin{equation}\label{fl}
iD_\tau\frac{\partial\psi}{\partial\xi}+\frac{1}{2}\frac{\partial^2\psi}{\partial\tau^2}+|\psi|^2D_\tau\psi=0.
\end{equation}
Here, $\psi(\xi,\tau)$ is the complex field envelope, and $\xi$ and $\tau$ denote propagation distance and retarded time, respectively. The real parameter $\epsilon$ in $D_\tau=1+i\epsilon\partial_\tau$ controls the space time coupling and self-steepening corrections~\cite{Lenells2009,ChenSong2014,Anderson1983}. This integrable approximation can be derived from Maxwell's equations for pulse propagation in single mode optical fibers~\cite{Lenells2009}, and Eq.~\eqref{fl} reduces to the focusing scalar NLSE at $\epsilon=0$.

Since the FL system is Lax integrable~\cite{LenellsFokas2009}, a fundamental scalar AB solution can be constructed using a Darboux transformation~\cite{He2012,Xu2015}. The solution takes the compact form (the background amplitude is set to unity)
\begin{eqnarray}\label{ab}
\psi(\xi,\tau)=\psi^{(0)}(\xi,\tau)\psi^{AB}(\xi,\tau).
\end{eqnarray}
Here, $\psi^{(0)}(\xi,\tau)$ denotes the plane wave background
\begin{equation}
 \begin{aligned}
\nonumber\psi^{(0)}(\xi,\tau)&=e^{i\theta},\theta=\kappa\tau+\beta\xi,& \beta=1-\frac{\kappa^2}{2(1-\epsilon\kappa)},
 \end{aligned}
\end{equation}
where $\kappa$ is the carrier frequency of the background wave. The exact breather factor is given by
\begin{equation}
 \psi^{\mathrm{AB}}(\xi,\tau)=
 \frac{\cosh(\mathcal{T}+i\alpha)
       +\chi\cos(\mathcal{X}+i\zeta)}
      {\cosh(\mathcal{T}+i\phi)
       +\chi\cos(\mathcal{X}+id)},
 \label{eq:scalar_AB}
\end{equation}
with
\begin{align}
 \mathcal{V}&=\frac{1}{(1-\epsilon\kappa)(p+q+1-\epsilon\kappa)},\phi=\frac12\arg\left(\frac{q^*}{p^*}\right),\nonumber\\
 \mathcal{X}&=-\frac{2h}{\epsilon}\tau-\frac{h[1+\operatorname{Re}(\mathcal{V})]}{\epsilon^2}\xi+\pi,\mathcal{T}=\frac{h\operatorname{Im}(\mathcal{V})}{\epsilon^2}\xi,\nonumber\\
 R&=\frac{q(p+1-\epsilon\kappa)}{p(q+1-\epsilon\kappa)},\alpha=\phi+\arg (R),\nonumber\\
 m&=(1-\epsilon\kappa)\left[\epsilon^2(1-\epsilon\kappa)-1\right],\zeta=d-\ln|R|,\nonumber\\
 r&=\sqrt{-m(m+1-\epsilon\kappa)-h^2},d=\frac12\ln\left|\frac qp\right|,\nonumber\\
 \nonumber\chi&=\frac{r}{\sqrt{h^2+r^2}},p=m-h+ir,q=m+h+ir.\nonumber
\end{align}
Here $m$, $h$, and $r$ are real, with $h>0$ and $r>0$. The parameters $p$ and $q$ are two distinct roots of the background spectral problem with equal imaginary parts. They satisfy the constraint
\begin{equation}
 \frac{
 2\epsilon^2(1-\epsilon\kappa)^2
 (p+q+1-\epsilon\kappa)
 }{
 (p+1-\epsilon\kappa)(q+1-\epsilon\kappa)
 }
 =2.
 \label{AB_root_constraint}
\end{equation}
The roots $p$ and $q$ are related to the spectral parameter $\lambda$ of the Lax pair by
\begin{equation}
 \lambda^2=
 \frac{
 2\epsilon^2(1-\epsilon\kappa)^2
 }{
 (p+1-\epsilon\kappa)(q+1-\epsilon\kappa)
 }.
 \label{eq:AB_spectral_parameter}
\end{equation}
The scalar AB in Eq.~\eqref{ab} is localized along the fiber, with its intensity approaching the background value as $\xi\to\pm\infty$. At fixed $\xi$, the intensity is periodic in retarded time $\tau$. From the cosine terms in the simplified solution, we obtain a temporal period of $\pi|\epsilon|/h$ and the corresponding frequency $\nu_{\mathrm{AB}}=h/(\pi|\epsilon|)$. We use this known scalar AB expression as the starting point for the critical limit, energy, spectral, and MI analyses below.

We first determine whether a finite period fundamental AB in the scalar FL system can develop unbounded amplification. We locate the global maximum of the squared modulus of the exact breather factor with respect to $\mathcal{T}$ and $\mathcal{X}$ and then examine its limit as $r\to0$ subject to the spectral constraints. At the critical background, the numerator term $\chi\cos(\mathcal{X}+i\zeta)$ becomes unbounded through $|\chi|\cosh\zeta\to\infty$, while the denominator remains finite and nonzero at the peak. The resulting critical background frequency and the limiting frequency of the AB are
\begin{equation}
\kappa^{\mathrm{c}}=\frac{2\epsilon^2-1}{2\epsilon^3},|\nu_{\mathrm{AB}}^{\mathrm{c}}|=\frac{1}{4\pi|\epsilon|^3},
\end{equation}
where the superscript $\mathrm{c}$ denotes a critical value. As an example, we choose $\epsilon=3/10$. The critical condition gives $\kappa^{\mathrm{c}}=-410/27$, and the limiting frequency is $|\nu_{\mathrm{AB}}^{\mathrm{c}}|=250/(27\pi)$. Fig.~\ref{fig1}(a) shows the peak amplitude of the scalar AB as a function of the frequency. As $\nu_{\mathrm{AB}}$ approaches $\nu_{\mathrm{AB}}^{\mathrm{c}}$, the peak amplitude increases without bound. The opposite trend holds for a fundamental AB in the scalar NLSE, whose peak amplitude decreases monotonically with increasing frequency and reaches its maximum in the zero frequency limit~\cite{Akhmediev1987,Karjanto2021,Dudley2009}.

The corresponding amplitude profiles are shown in the lower panels of Fig.~\ref{fig1}. At $\nu_{\mathrm{AB}}\simeq2.64$, the peak amplitude of the scalar AB is $4$. Increasing the frequency to $\nu_{\mathrm{AB}}\simeq2.94$ raises this peak to $10$. As the frequency increases toward its critical value, the breather becomes more tightly localized along the fiber. At $\kappa=\kappa^{\mathrm{c}}$, its characteristic length scale $r/h$ tends to zero as $\nu_{\mathrm{AB}}\to\nu_{\mathrm{AB}}^{\mathrm{c}}$.

After an AB grows and decays, the optical field recovers its background amplitude but can retain a net phase shift~\cite{Devine2011,YuZhao2024}. After removing the plane wave background phase, we define this shift $\Delta\Phi$ as the phase at $\xi\to+\infty$ relative to that at $\xi\to-\infty$. For ABs in the NLSE, the phase shift admits a continuous representation that decreases monotonically from $2\pi$ to zero with increasing frequency. Taking the limits $\xi\to\pm\infty$ in Eq.~\eqref{eq:scalar_AB} gives the net phase shift of the scalar FL breather $\Delta\Phi=2\,\operatorname{sgn}(\operatorname{Im}\mathcal{V})\arg(R)$. The quantity $R=|q/p|^2$ remains real and positive throughout the admissible range of frequencies. Hence $\arg(R)=0$, and the net phase shift is zero modulo $2\pi$ across this range, as shown in Fig.~\ref{fig1}(b).

\subsection{Energy evolution and Fourier spectra}\label{spectrum}

\begin{figure}[t]
	\begin{center}
		\subfigure{\includegraphics[width=\columnwidth]{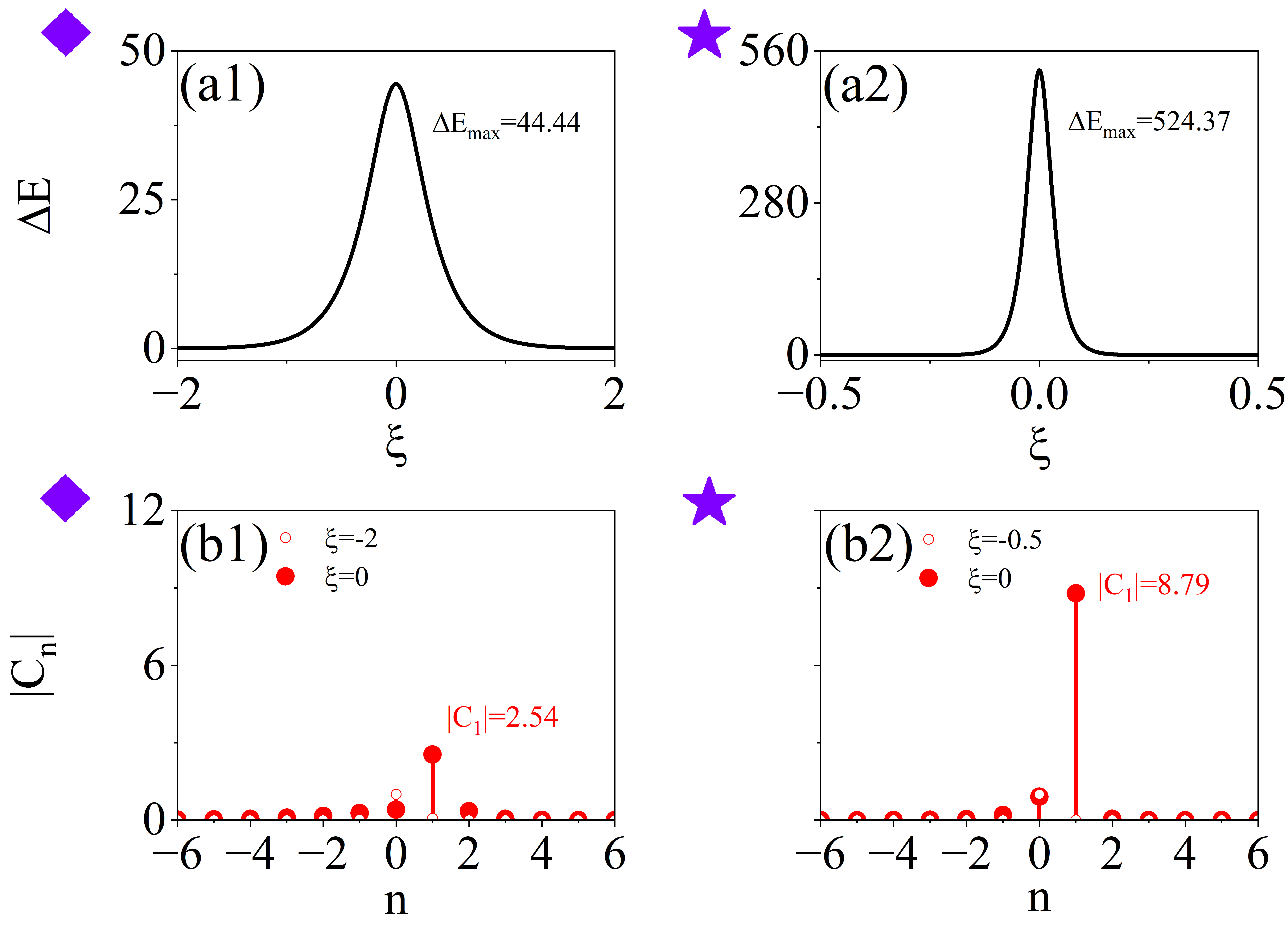}}
	\end{center}
	\caption{
Effective energy and Fourier spectra of the scalar ABs marked in Fig.~\ref{fig1} by the purple diamond (left column) and the purple star (right column). (a1) and (a2) Effective energy $\Delta E(\xi)$ as a function of propagation distance $\xi$, calculated by integrating the background-subtracted intensity over 20 temporal periods. (b1) and (b2) Fourier amplitudes $|C_n|$ as a function of $n$. Open red circles show the spectra at $\xi=-2$ in (b1) and $\xi=-0.5$ in (b2). Filled red circles show the spectra at $\xi=0$, where both breathers reach their peak amplitudes. All other parameters are as in Fig.~\ref{fig1}.
}\label{fig2}
\end{figure}

The peak amplitude alone does not show how the amplification is distributed among the spectral modes, so we examine the background subtracted energy and Fourier spectrum. For the NLSE, the background subtracted energy over one temporal period is conserved during AB evolution~\cite{Alejo2019}, whereas the derivative corrections in the FL system allow it to vary. We define $\Delta E(\xi)=\int_{-L/2}^{L/2}[|\psi(\xi,\tau)|^2-|\psi^{(0)}(\xi,\tau)|^2]\,d\tau$, where $|\psi^{(0)}|=1$ and $L$ is an integer multiple of $T_{\mathrm{AB}}=1/\nu_{\mathrm{AB}}$. For the two ABs in Fig.~\ref{fig1}, Figs.~\ref{fig2}(a1) and~\ref{fig2}(a2) show $\Delta E$ evaluated with $L=20T_{\mathrm{AB}}$. In both cases, $\Delta E$ increases during breather formation, reaches its maximum at the peak plane, and returns to zero during decay. This maximum is larger for the higher frequency AB and diverges as $\nu_{\mathrm{AB}}\to\nu_{\mathrm{AB}}^{\mathrm c}$.

To identify the spectral modes responsible for this energy enhancement, we next analyze the Fourier spectra of the periodic ABs. After removing the carrier factor $e^{i\kappa\tau}$, the field is periodic in $\tau$ and admits the discrete spectral expansion
\begin{equation}
\psi(\xi,\tau)
=\sum_{n\in\mathbb Z}C_n(\xi)
e^{i(\kappa+2\pi n\nu_{\mathrm{AB}})\tau},
\end{equation}
where $2\pi\nu_{\mathrm{AB}}$ is the angular frequency, and the Fourier coefficients $C_n(\xi)$ are given by
\begin{equation}
C_n(\xi)
=\frac{1}{T_{\mathrm{AB}}}
\int_{-T_{\mathrm{AB}}/2}^{T_{\mathrm{AB}}/2}
\psi(\xi,\tau)
e^{-i(\kappa+2\pi n\nu_{\mathrm{AB}})\tau}\,d\tau.
\label{eq:AB_Fourier_definition}
\end{equation}

Here $n$ denotes the harmonic order relative to the carrier. We evaluate this integral exactly using the residue theorem~\cite{Karjanto2022,Chen2021} and obtain
\begin{equation}
\begin{aligned}
C_n(\xi)
={}&
\frac{e^{i\beta\xi+n(d-i\mathcal X_0)}
\varrho^{|n|}}{\mathcal D}
\\
&\times
\begin{cases}
\displaystyle
\mathcal N+
\frac{\chi\varrho}{2}
\left(|R|+\frac{1}{|R|}\right),
& n=0,
\\[9pt]
\displaystyle
\mathcal N+
\frac{\chi}{2}
\left(
\frac{1}{\varrho|R|}
+\varrho|R|
\right),
& n>0,
\\[9pt]
\displaystyle
\mathcal N+
\frac{\chi}{2}
\left(
\frac{|R|}{\varrho}
+\frac{\varrho}{|R|}
\right),
& n<0,
\end{cases}
\end{aligned}
\label{eq:AB_exact_Fourier_coefficients}
\end{equation}
where
\begin{equation}
\begin{aligned}
\nonumber\mathcal{X}_0&=-\frac{h[1+\operatorname{Re}(\mathcal V)]}{\epsilon^2}\xi+\pi,\\
\varrho&=\frac{-\chi}{\cosh(\mathcal T+i\phi)+\mathcal D},\\
\mathcal{D}&=\sqrt{\cosh^2(\mathcal T+i\phi)-\chi^2},\\
\mathcal N&=\cosh(\mathcal T+i\alpha).
\end{aligned}
\label{eq:AB_Fourier_auxiliary}
\end{equation}
Eq.~\eqref{eq:AB_exact_Fourier_coefficients} gives the carrier and both sideband families explicitly. The spectrum of the scalar FL breather is asymmetric, whereas that of the scalar NLSE breather is symmetric~\cite{Hammani2011,Akhmediev2011Spectra,Chin2015,Karjanto2022}. As $\xi\to\pm\infty$, the energy resides in the carrier mode $n=0$; during breather formation, the sidebands grow while the carrier decreases. At the peak plane in Fig.~\ref{fig2}, the positive first order sideband is strongly enhanced. Its amplitude and the peak effective energy both increase with $\nu_{\mathrm{AB}}$, and $|C_{+1}|$ diverges as $\nu_{\mathrm{AB}}\to\nu_{\mathrm{AB}}^{\mathrm c}$. This spectral singularity motivates the MI analysis below.

\subsection{Modulation instability and its relation to breather amplification}\label{sec:MI}

\begin{figure}[t]
\centering
\includegraphics[width=\columnwidth]{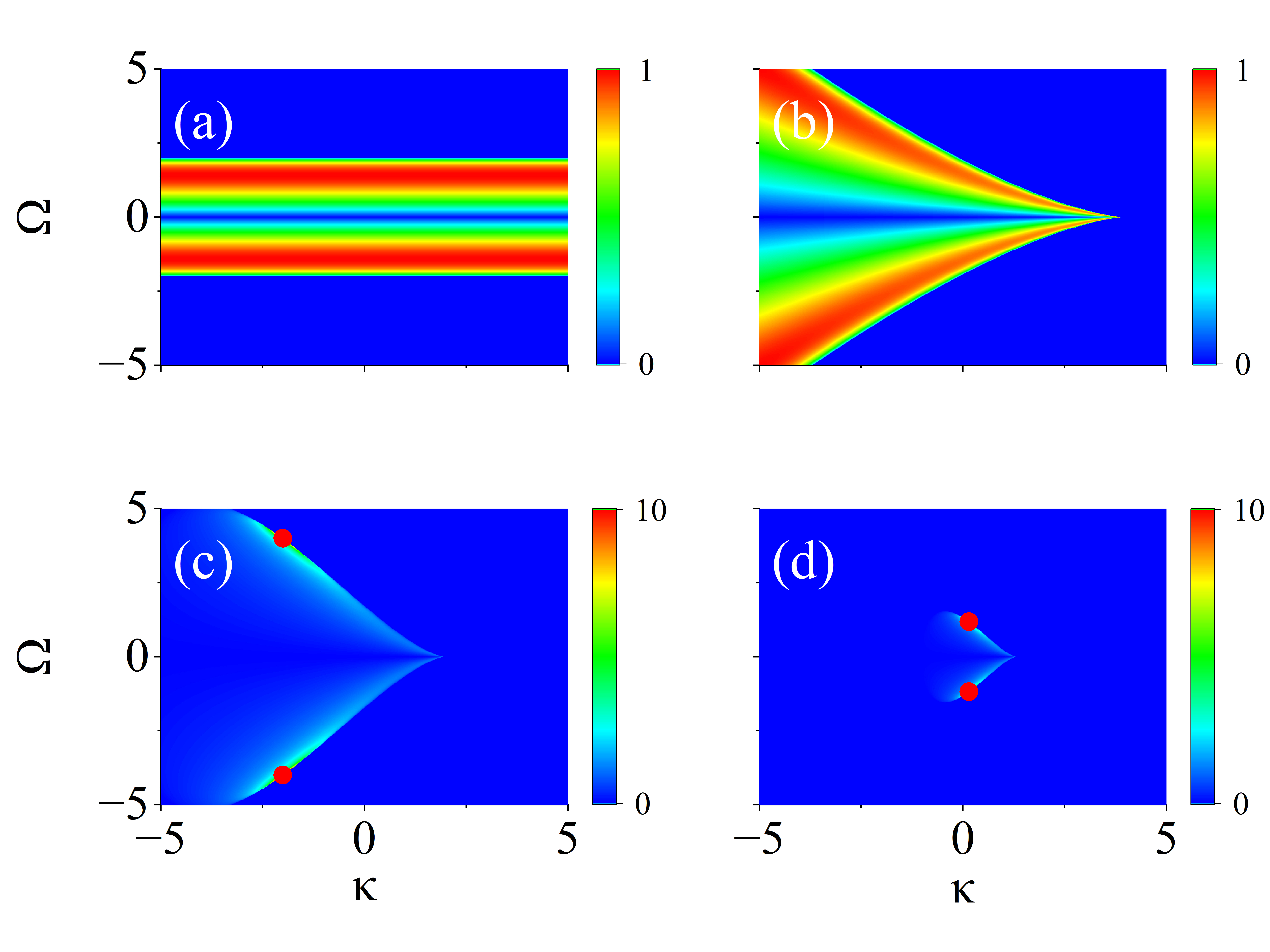}
\caption{
MI gain for different values of $\epsilon$. Panels (a)-(d) correspond to $\epsilon=0$, $1/4$, $1/2$, and $3/4$, respectively. The horizontal and vertical coordinates are the background frequency $\kappa$ and the angular perturbation frequency $\Omega$, respectively. Colors represent the MI gain. The red markers in panels (c) and (d) indicate the critical locations where the MI gain diverges. As $\epsilon\to0$, the critical points recede to infinity, so no gain divergence occurs in panel (a). In panel (b), the critical points are located at $(\kappa,\Omega)=(-28,\pm32)$, outside the displayed range.
}
\label{fig3}
\end{figure}

The positive first order sideband that dominates the spectrum at the breather peak is weak in the initial stage of propagation, when the field is close to its continuous wave background. In this regime, the MI gain determines the exponential growth rate of the modulation along the fiber~\cite{Dudley2009,Bendahmane2015,Wen2016}. We therefore examine whether the MI gain diverges in the same finite frequency limit as the AB peak amplitude, with the background frequency fixed at $\kappa=\kappa^{\mathrm{c}}$. We consider the same unit amplitude plane wave background and introduce weak perturbations in the following form~\cite{Baronio2015,Wen2016}
\begin{equation}
\begin{aligned}
\psi_{p}=\psi^{(0)}
\Bigl\{1+\eta^{+} e^{-i\Omega(\mu\xi-\tau)}+\eta^{-*}e^{i\Omega(\mu^*\xi-\tau)}
\Bigr\},
\end{aligned}
\label{eq:perturb}
\end{equation}
where $\eta^{+}$ and $\eta^{-}$ are small complex perturbations, $\mu$ is the complex eigenvalue to be determined, and $\Omega$ is the angular perturbation frequency, corresponding to the perturbation frequency $\nu_p=\Omega/(2\pi)$. Substituting Eq.~\eqref{eq:perturb} into the FL equation and neglecting higher order terms in $\eta^{+}$ and $\eta^{-}$, we obtain the following linear eigenvalue problem
\begin{equation}
\begin{gathered}
\mathbf{H}\boldsymbol{\eta}
=\Omega\mu\,\mathbf{M}\boldsymbol{\eta},\boldsymbol{\eta}=(\eta^{+},\eta^{-})^{\mathsf T},
\end{gathered}
\label{eq:pencil}
\end{equation}
where
\begin{equation}
\begin{aligned}
\nonumber\mathbf{H}&=
\begin{pmatrix}
H_{+} & -(1-\epsilon \kappa)
\\
1-\epsilon \kappa & H_{-}
\end{pmatrix},\\
\mathbf{M}&=\operatorname{diag}\bigl(1-\epsilon \kappa-\epsilon\Omega,\,1-\epsilon \kappa+\epsilon\Omega\bigr),\\
H_{\pm}&=\pm\frac{\Omega^2}{2}+v\Omega\mp(1-\epsilon \kappa),\\
v&=\kappa+\epsilon(1-\beta),\beta=1-\frac{\kappa^2}{2(1-\epsilon \kappa)}.
\end{aligned}
\end{equation}

To distinguish a genuine gain divergence from an apparent pole introduced by $\mathbf{M}^{-1}$, we determine the generalized eigenvalues directly from
\begin{equation}
\det(\mathbf{H}-\Omega\mu\mathbf{M})=0,
\label{eq:MI_characteristic}
\end{equation}
and examine its roots in the limit $\det\mathbf{M}\to0$. A pole is retained as a genuine MI singularity only when $|\Omega\operatorname{Im}\mu|$ diverges; poles with finite limiting gain are excluded.

Numerical solution of the generalized eigenvalue problem~\cite{MolerStewart1973} yields the MI growth rate $\gamma_h=|\Omega\operatorname{Im}(\mu)|$, which depends on $\kappa$, $\epsilon$, and $\Omega$. Fig.~\ref{fig3} shows how the instability region and gain change with $\epsilon$. At $\epsilon=0$, the stability problem reduces to that of the focusing scalar NLSE, with an instability band $0<|\Omega|<2$ independent of $\kappa$~\cite{Agrawal2019,Dudley2009}. As $\epsilon$ increases, the instability region narrows and exhibits larger gains.

For $\epsilon\neq0$, this limiting analysis gives $\kappa^{\mathrm{inf}}=\frac{2\epsilon^2-1}{2\epsilon^3}$ and $|\Omega^{\mathrm{inf}}|=\frac{1}{2|\epsilon|^3}$. In the full $(\kappa,\Omega)$ plane containing both positive and negative frequencies, these coordinates give two symmetric locations. As $\epsilon\to0$, both $|\kappa^{\mathrm{inf}}|$ and $|\Omega^{\mathrm{inf}}|$ tend to infinity. Therefore, this gain divergence at finite background frequency and finite perturbation frequencies disappears in the NLSE limit.

Using the relation $\nu_p=\Omega/(2\pi)$ between the ordinary perturbation frequency and the angular frequency, the critical perturbation frequency can be written as
\begin{equation}
|\nu_p^{\mathrm{inf}}|
=\frac{|\Omega^{\mathrm{inf}}|}{2\pi}
=\frac{1}{4\pi|\epsilon|^3}
=|\nu_{\mathrm{AB}}^{\mathrm c}|.
\label{eq:MI_AB_critical_frequency}
\end{equation}
This coincidence can be traced to a common critical degeneration in the exact and linearized spectral problems. In the exact AB, the spectral root limit $r\to0$ at $\kappa=\kappa^{\mathrm c}$ and $|\Omega|=2\pi\nu_{\mathrm{AB}}^{\mathrm c}$ drives both the peak factor $|\chi|\cosh\zeta$ and the positive first order Fourier amplitude $|C_{+1}|$ to infinity, while the denominator at the peak remains finite and nonzero. At the same critical background frequency, $\mathbf M$ loses rank at $|\Omega|=|\Omega^{\mathrm{inf}}|$, where $1-\epsilon\kappa^{\mathrm c}=|\epsilon\Omega^{\mathrm{inf}}|$. The linearized eigenvalue problem gives $\gamma_h=|\operatorname{Im}(\Omega\mu)|\to\infty$. Thus, the nonlinear AB amplification and the MI gain divergence are two manifestations of the same critical spectral limit.

\subsection{Numerical excitation of Akhmediev breathers by weak harmonic modulation}\label{num}

\begin{figure}[t]
\centering
\includegraphics[width=\columnwidth]{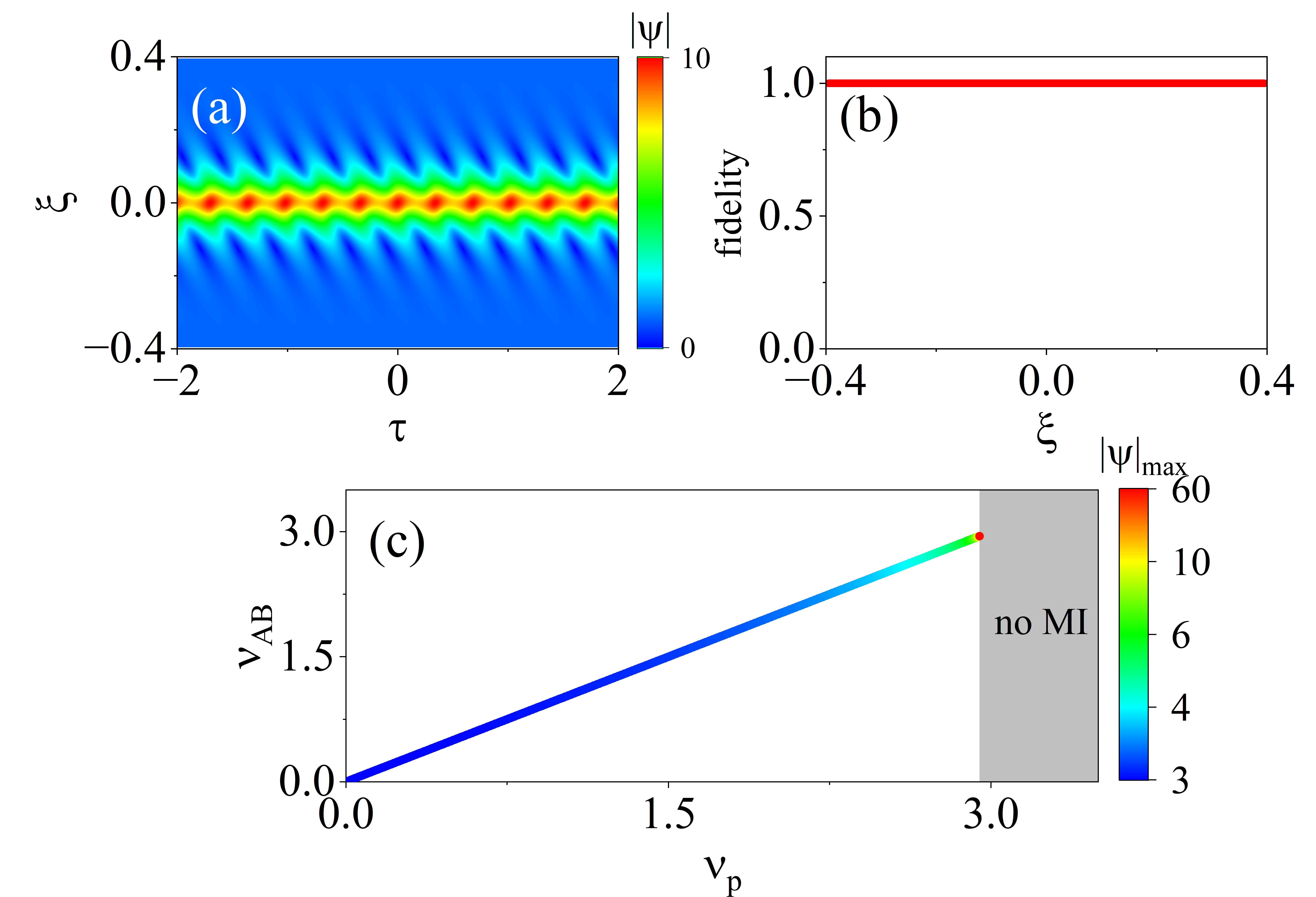}
\caption{
Controlled excitation of a high-amplitude scalar AB. (a) Numerical evolution generated from the weak harmonic initial condition in Eq.~\eqref{eq:harmonic_initial_condition}. (b) Fidelity as a function of the propagation coordinate $\xi$, shown by the red solid curve. It is shown that the fidelity between the numerical results and the exact solutions remains nearly equal to 1. (c) Frequency and peak amplitude of the AB excited at different input frequencies. The color indicates the peak amplitude. The gray region denotes input frequencies above $250/(27\pi)$, where no AB is excited by the weak harmonic modulation. Other parameters: $\epsilon=3/10$ and $\kappa=-410/27$.
}
\label{fig:controlled_excitation}
\end{figure}

Having identified the unstable branch and frequency interval associated with the ultra-high-amplitude ABs, we now examine whether a weak modulation within this interval can excite the corresponding nonlinear state. However, directly preparing the initial profile prescribed by an exact solution is experimentally challenging, motivating the design of simple initial conditions that evolve into a selected breather mode with high fidelity~\cite{Erkintalo2011Initial,Qin2026}. We consider the scalar AB in Fig.~\ref{fig1}(d), whose peak amplitude is ten times the background amplitude. At the input plane $\xi_0=-0.4$, the exact AB is close to the plane wave background, with a weak modulation dominated by its fundamental frequency $\nu_{\mathrm{AB}}$. The resulting initial condition can be written in the following cosine form
\begin{equation}
\psi(\xi_0,\tau)
=e^{i\kappa\tau}
\left[1+\rho\cos(2\pi\nu_p\tau)\right],
\label{eq:harmonic_initial_condition}
\end{equation}
where $\rho$ is a generally complex modulation amplitude and determines the position at which the AB emerges. Larger values of $|\rho|$ lead to earlier AB formation along the propagation direction. Here, $\nu_p$ is the perturbation frequency, related to the angular frequency by $\Omega=2\pi\nu_p$. Fig.~\ref{fig:controlled_excitation}(a) shows the numerical evolution. The initially weak modulation develops into a high-amplitude AB and subsequently returns toward the background, with both the peak amplitude and complex field profile closely matching the exact solution. To quantify this agreement, we calculate the fidelity between the numerical and exact fields at each propagation distance~\cite{Qin2026}:
\begin{small}
\begin{equation}
F(\xi)=
\frac{
\left|
\displaystyle\int_{-L/2}^{L/2}
[\psi^{\mathrm{ex}}(\xi,\tau)]^*
\psi^{\mathrm{num}}(\xi,\tau)\,d\tau
\right|^2
}{
\displaystyle
\left(\int_{-L/2}^{L/2}
|\psi^{\mathrm{ex}}(\xi,\tau)|^2\,d\tau\right)
\left(\int_{-L/2}^{L/2}
|\psi^{\mathrm{num}}(\xi,\tau)|^2\,d\tau\right)
},
\label{eq:excitation_fidelity}
\end{equation}
\end{small}
where the superscripts ``ex'' and ``num'' denote the exact and numerical fields, respectively. The integrals extend over the entire computational domain $[-L/2,L/2]$, whose length $L$ is an integer multiple of the breather period. As shown in Fig.~\ref{fig:controlled_excitation}(b), the fidelity remains close to unity throughout the formation and decay of the high amplitude AB.

Experimentally, the perturbation frequency can be set by the drive frequency of an intensity modulator or by the frequency separation between a pump and a weak seed~\cite{Hammani2011,Feng2014,Tai1986Train,Copie2022,Kibler2010,Frisquet2016}. We therefore vary $\nu_p$ in Eq.~\eqref{eq:harmonic_initial_condition}. As shown in Fig.~\ref{fig:controlled_excitation}(c), the excited breather satisfies $\nu_{\mathrm{AB}}=\nu_p$ throughout the instability interval $0<\nu_p<\nu_{\mathrm{AB}}^{\mathrm c}$, and its peak amplitude increases as $\nu_p$ approaches $\nu_{\mathrm{AB}}^{\mathrm c}=250/(27\pi)$. At the critical point, the MI gain diverges but the propagation width of the corresponding AB vanishes, precluding excitation of a finite width breather. For $\nu_p>\nu_{\mathrm{AB}}^{\mathrm c}$, the background has no MI gain at the imposed frequency, and the weak modulation does not excite the corresponding AB. Thus, $\nu_p$ directly controls the temporal period and the attainable finite peak amplification.

\section{Ultra-high-amplitude Akhmediev breathers in the coupled Fokas-Lenells system}\label{sec:vector}

\subsection{Component dependent amplification and profile classification}\label{sec:CFL_AB}
In the preceding sections, we analyzed ultra-high-amplitude ABs associated with a singular MI spectrum and their properties in the scalar FL system. To account for the interaction of two coupled field components in a birefringent optical fiber~\cite{Menyuk1987,Murdoch1995}, we now extend the analysis to the CFL system. We investigate whether ultra-high-amplitude ABs associated with a singular MI spectrum persist in this coupled setting and how their properties differ from those of their scalar counterparts. The CFL system is given by~\cite{Guo2012,Chen2018,Ye2019}:
\begin{small}
\begin{subequations}\label{cfl}
\begin{align}
iD_\tau\frac{\partial\psi_1}{\partial\xi}
+\frac{1}{2}\frac{\partial^2\psi_1}{\partial\tau^2}
+(2|\psi_1|^2+|\psi_2|^2)D_\tau\psi_1
+\psi_1\psi_2^*D_\tau\psi_2
&=0,\\
iD_\tau\frac{\partial\psi_2}{\partial\xi}
+\frac{1}{2}\frac{\partial^2\psi_2}{\partial\tau^2}
+(2|\psi_2|^2+|\psi_1|^2)D_\tau\psi_2
+\psi_2\psi_1^*D_\tau\psi_1
&=0.
\end{align}
\end{subequations}
\end{small}

Here, $\psi_j$ ($j=1,2$) are the complex envelopes of the two field components. Compared with the scalar FL equation, Eqs.~\eqref{cfl} include nonlinear coupling between the two components through cross phase modulation and derivative nonlinearities~\cite{Ye2019}. At $\epsilon=0$, Eqs.~\eqref{cfl} reduce to the two-component focusing Manakov model~\cite{Manakov1974,Ye2019}. Using the Darboux transformation~\cite{Zhang2017,Du2021,Ling2018}, we obtain a fundamental vector AB solution, with the detailed derivation presented in Appendix~\ref{app:AB_solution}. The solution takes the compact form (these background amplitudes are scaled to be 1)
\begin{eqnarray}\label{abb}
\psi_j(\xi,\tau)=\psi_j^{(0)}(\xi,\tau)\psi_j^{AB}(\xi,\tau).
\end{eqnarray}
Here, $\psi_j^{(0)}(\xi,\tau)$ denotes the $j$-th component of the vector plane wave background
\begin{eqnarray}\label{psi0}
\nonumber&\psi_j^{(0)}(\xi,\tau)=e^{i\theta_j},\theta_j=\kappa_j\tau+\beta_j\xi,\\
\nonumber&\beta_1=\frac{8-\kappa_1^2-6\epsilon\kappa_1-2\epsilon\kappa_2}{2(1-\epsilon\kappa_1)},\beta_2=\frac{8-\kappa_2^2-6\epsilon\kappa_2-2\epsilon\kappa_1}{2(1-\epsilon\kappa_2)},
\end{eqnarray}
where $\kappa_j$ are the carrier frequencies of the background waves. The exact breather factor is given by
\begin{equation}
 \psi_j^{AB}(\xi,\tau)=
 \frac{\cosh(\mathcal{T}+i\alpha_j)+\chi\cos(\mathcal{X}+i\zeta_j)}
      {\cosh(\mathcal{T}+i\phi)+\chi\cos(\mathcal{X}+id)},
\label{eq:CFL_AB_factor}
\end{equation}
with
\begin{eqnarray}
 \nonumber&\alpha_j=\phi+\arg(R_j),\qquad \zeta_j=d-\ln|R_j|,\\
 \nonumber&\mathcal{V}=\frac{\lambda^2[p+q+2-\epsilon(\kappa_1+\kappa_2)]-2}{2(1-\epsilon\kappa_1)(1-\epsilon\kappa_2)},d=\frac12\ln\left|\frac qp\right|,\\
 \nonumber&\phi=\frac12\arg\left(\frac{\bar q}{\bar p}\right),\chi=\frac{r}{\sqrt{h^2+r^2}},\vartheta=\arg(r+i h),\\
 \nonumber&\mathcal{T}=\frac{h\Im(\mathcal{V})}{\epsilon^2}\xi+d,\\
 \nonumber&\mathcal{X}=-\frac{2h}{\epsilon}\tau-\frac{h(1+\Re(\mathcal{V}))}{\epsilon^2}\xi+\vartheta-\phi,\\
 \nonumber&R_j=\frac{q(p+1-\epsilon\kappa_j)}{p(q+1-\epsilon\kappa_j)},\\
 \nonumber &p=m-h+i r,q=m+h+i r,\qquad h>0,r\ne0.
\end{eqnarray}
Here $m$, $h$, and $r$ are real. The parameters $p$ and $q$ are two distinct roots of the background spectral problem with equal imaginary parts. They satisfy the constraint
\begin{equation}\label{eq:CFL_AB_root_constraint}
\sum_{j=1}^{2}
\frac{
4\epsilon^{2}(1-\epsilon\kappa_j)^{2}
(p+q+1-\epsilon\kappa_j)
}{
(p+1-\epsilon\kappa_j)
(q+1-\epsilon\kappa_j)
}
=2.
\end{equation}

The corresponding spectral parameter $\lambda$ of the associated Lax pair is determined by
\begin{equation}
\lambda^{2}
=
\sum_{j=1}^{2}
\frac{
4\epsilon^{2}(1-\epsilon\kappa_j)^{2}
}{
(p+1-\epsilon\kappa_j)
(q+1-\epsilon\kappa_j)
}.
\label{eq:CFL_AB_spectral_parameter}
\end{equation}
In contrast to the scalar AB family considered above, the vector solution in Eq.~\eqref{abb} admits a transition to a periodic wave. Propagation localization requires $\operatorname{Im}\mathcal{V}\ne0$, which is equivalent to $4\epsilon^2-2\epsilon^3(\kappa_1+\kappa_2)\ne1$. When $4\epsilon^2-2\epsilon^3(\kappa_1+\kappa_2)=1$, we have $\operatorname{Im}\mathcal{V}=0$; the spectral constraints further give $\mathcal{V}=0$. Hence $\mathcal{T}=d$ becomes independent of $\xi$, and the coefficient of $\xi$ in $\mathcal{X}$ reduces to $-h/\epsilon^2$. The envelope then loses its propagation localization while retaining its temporal periodicity, and the AB degenerates into a periodic wave.

\begin{figure}[t]
	\begin{center}
		\subfigure{\includegraphics[width=\columnwidth]{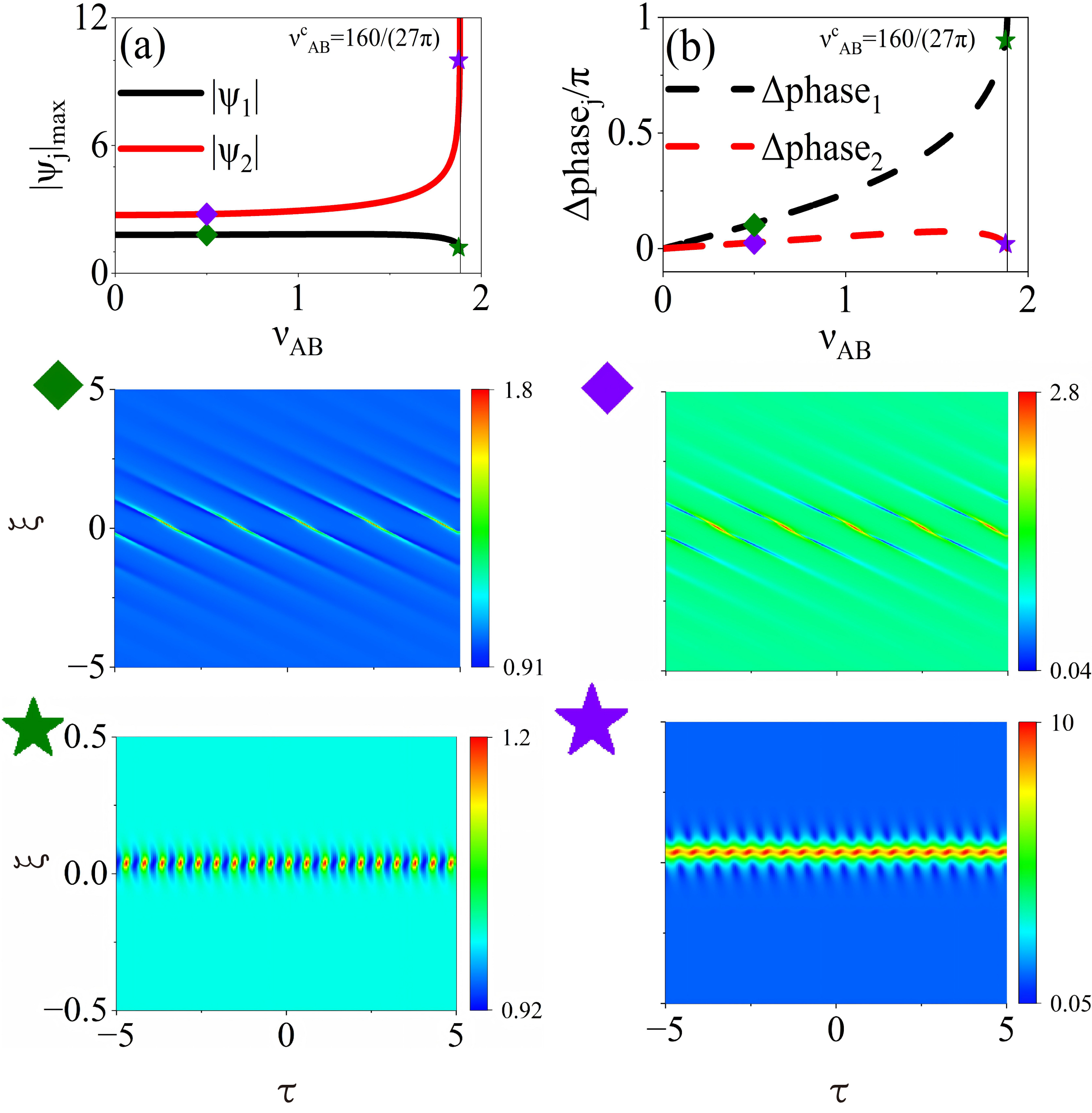}}
	\end{center}
	\caption{
Peak amplitudes, phase differences, and representative profiles of the vector ABs. (a) Peak amplitudes of the first (black) and second (red) components versus $\nu_{\mathrm{AB}}$. (b) Corresponding background subtracted phase differences. The vector AB branch terminates at $\nu_{\mathrm{AB}}^{\mathrm c}=160/(27\pi)$. The lower panels show $|\psi_1|$ (left) and $|\psi_2|$ (right) at the frequencies marked by diamonds (upper row, $\nu_{\mathrm{AB}}=0.50$) and stars (lower row, $\nu_{\mathrm{AB}}\simeq1.88$). At the diamond, the component peaks are approximately $(1.81,2.77)$; at the star, the second-component peak reaches $10$, corresponding to a peak intensity of $100$ times its background intensity. Other parameters are $\epsilon=3/10$ and $k=230/27$.
}\label{fig5}
\end{figure}

We first examine whether the unbounded amplification found in the scalar FL system persists in the vector family and how it is distributed between the two components. For simplicity, we restrict the following analysis to opposite carrier frequencies, $\kappa_1=-\kappa_2=k$. Applying the same limit analysis as in the scalar case gives the critical conditions
\begin{equation}
|k^{\mathrm{c}}|=\frac{|1-6\epsilon^2|}{2|\epsilon|^3},|\nu_{\mathrm{AB}}^{\mathrm{c}}|=\frac{|1-4\epsilon^2|}{4\pi|\epsilon|^3},
\end{equation}
The superscript $\mathrm{c}$ denotes a critical value. As a representative example, we choose $\epsilon=3/10$, for which the critical conditions give $|k|=230/27$ and $\nu_{\mathrm{AB}}^{\mathrm c}=160/(27\pi)$. Fig.~\ref{fig5}(a) shows the peak amplitudes of both components as functions of the frequency for the positive branch $k=230/27$. As $\nu_{\mathrm{AB}}$ approaches $\nu_{\mathrm{AB}}^{\mathrm c}$, the second component peak increases without bound, whereas the first-component peak approaches the unit background amplitude. The lower panels of Fig.~\ref{fig5} illustrate this contrast: the second-component peak is approximately $2.77$ at $\nu_{\mathrm{AB}}=0.50$ and reaches $10$ at $\nu_{\mathrm{AB}}\simeq1.88$. Reversing the sign of $k$ interchanges the two components, so for $k=-230/27$ it is the first component whose peak amplitude diverges.

The phase response of vector ABs also differs from that of the scalar ABs on the critical background, whose asymptotic phase difference is zero. Using the same background subtracted phase convention for each component, we obtain $\Delta\Phi_j=2\operatorname{sgn}(\operatorname{Im}\mathcal{V})\arg(R_j)$. On the continuous branches displayed in Fig.~\ref{fig5}(b), $\Delta\Phi_1$ increases monotonically with $\nu_{\mathrm{AB}}$ and approaches $\pi$, whereas $\Delta\Phi_2$ exhibits a nonmonotonic dependence, reaching a maximum at $\nu_{\mathrm{AB}}\simeq1.56$ before decreasing toward zero. Thus, as the limiting frequency is approached, the component with the divergent peak becomes asymptotically phase matched between its two propagation tails, whereas the component whose peak approaches the unit background amplitude retains a phase difference of $\pi$.

\begin{table}[t]
\caption{Classification of component AB profiles.}
\label{tab:AB_classification}
\centering
\begin{tabular}{ccccc}
\hline\hline
$\Delta_{+,j}$ & $\Delta_{-,j}$
& Peaks & Valleys & Profile \\
\hline
$\geq0$ & $\geq0$ & 1 & 1 & One peak-one valley \\
$\geq0$ & $<0$    & 1 & 2 & Eye-shaped \\
$<0$    & $\geq0$ & 2 & 1 & Anti-eye-shaped \\
$<0$    & $<0$    & 2 & 2 & Four-petal \\
\hline\hline
\end{tabular}
\end{table}

\begin{figure*}[t]
\centering
\includegraphics[width=\textwidth]{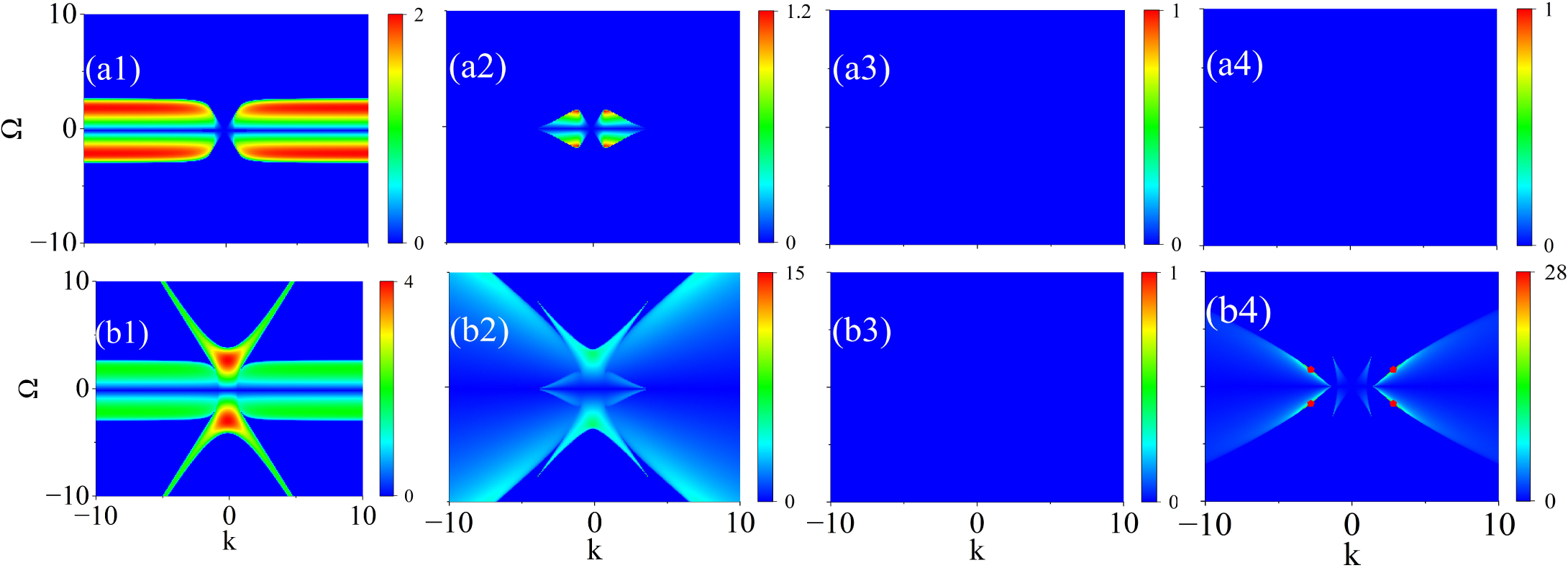}
\caption{
MI gain for different values of $\epsilon$. Columns 1-4 correspond to $\epsilon=0$, $1/4$, $1/2$, and $3/4$, respectively. The upper and lower rows correspond to the first and second instability branches, respectively. The horizontal and vertical coordinates are the background frequency $k$ and the angular perturbation frequency $\Omega$, respectively. Colors represent the gain of each branch. The red markers in panel (b4) indicate the locations where the MI gain diverges. As $\epsilon\to0$, the critical points recede to infinity, so no gain divergence occurs in the first column. In the second column, the critical points are located at $(k,\Omega)=(\pm20,\pm24)$, outside the displayed range.
}
\label{fig6}
\end{figure*}

We classify each component by the numbers of local intensity maxima and minima within one temporal period over the full propagation range, following the local extremum analysis for vector ABs in the Manakov system~\cite{Chen2021}. This gives the four profiles summarized in Table~\ref{tab:AB_classification}: one-peak and one-valley, eye-shaped, anti-eye-shaped, and four-petal. Their boundaries are determined by the signs of $\Delta_{\pm,j}=(2-a)B_j^2-aC_j^2\pm2A_jB_j$, where
\begin{align}
a&=\frac12\left(
1+\frac{\operatorname{Re}(pq)}{|pq|}
\right),
\nonumber\\
\nonumber A_j&=
\frac{B_j^2+C_j^2}{4}
+\frac{2r(m+1-\epsilon\kappa_j)}{|pq|}
\operatorname{Im}G_j,
\\
B_j&=
\frac{4|r(1-\epsilon\kappa_j)|\sqrt{h^2+r^2}}{|pq|}
\left|\operatorname{Re}\left(
\frac{G_j}{\sqrt{pq}}
\right)\right|,
\nonumber\\
C_j&=
\frac{4|r(1-\epsilon\kappa_j)|\sqrt{h^2+r^2}}{|pq|}
\left|\operatorname{Im}\left(
\frac{G_j}{\sqrt{pq}}
\right)\right|,
\nonumber\\
\nonumber&{G_j={\frac{pq}{(p+1-\epsilon\kappa_j)(q+1-\epsilon\kappa_j)}}}.
\label{eq:morphology_coefficients}
\end{align}
The conditions $\Delta_{+,j}=0$ and $\Delta_{-,j}=0$ define the morphology boundaries. For scalar ABs, the spectral constraint reduces the discriminants to $\Delta_\pm=B(B\pm2A)$, with $A>0$ and $B>0$, so the admissible profiles are eye-shaped or have one peak and one valley. At the critical background frequency $\kappa=\kappa^{\mathrm c}$, $2A>B$ throughout the admissible frequency interval, so every scalar AB on this background is eye-shaped, including the two examples in Fig.~\ref{fig1}.

\subsection{Modulation instability and the periodic wave limit}\label{sec:CFL_MI}
At the critical background frequency, the peak amplitude of one component of the vector AB grows without bound as the frequency approaches $\nu_{\mathrm{AB}}^{\mathrm{c}}$. We now examine whether the MI gain of the underlying plane wave also diverges in this limit. As in the scalar case, we perturb the two background components as
\begin{equation}
\begin{aligned}
\psi_{jp}=\psi_j^{(0)}
\Bigl\{1+\eta_j^{+} e^{-i\Omega(\mu\xi-\tau)}+\eta_j^{-*}e^{i\Omega(\mu^*\xi-\tau)}
\Bigr\},
\end{aligned}
\label{eq:CFL_perturb}
\end{equation}
where $\eta_j^{\pm}$ are small complex perturbation amplitudes. Retaining terms linear in these amplitudes gives the four dimensional eigenvalue problem
\begin{equation}
\begin{gathered}
\mathbf{H}\boldsymbol{\eta}=\Omega\mu\,\mathbf{M}\boldsymbol{\eta},\\
\boldsymbol{\eta}=(\eta_1^{+},\eta_1^{-},\eta_2^{+},\eta_2^{-})^{\mathsf T},
\end{gathered}
\label{eq:CFL_pencil}
\end{equation}
with
\begin{equation*}
\setlength{\arraycolsep}{1.5pt}
\begin{gathered}
\mathbf{H}=
\begin{pmatrix}
H_{1,+} & -2(1-\epsilon k) & \epsilon\Omega-2 & -2 \\
2(1-\epsilon k) & H_{1,-} & 2 & 2+\epsilon\Omega \\
\epsilon\Omega-2 & -2 & H_{2,+} & -2(1+\epsilon k) \\
2 & 2+\epsilon\Omega & 2(1+\epsilon k) & H_{2,-}
\end{pmatrix},
\\[4pt]
\begin{aligned}
\mathbf{M}=\operatorname{diag}\bigl(
&1-\epsilon k-\epsilon\Omega,\,1-\epsilon k+\epsilon\Omega,\\
&1+\epsilon k-\epsilon\Omega,\,1+\epsilon k+\epsilon\Omega\bigr),
\end{aligned}
\\[4pt]
\begin{aligned}
H_{1,\pm}&=\pm\frac{\Omega^2}{2}+v_1\Omega\mp2(1-\epsilon k),\\
H_{2,\pm}&=\pm\frac{\Omega^2}{2}+v_2\Omega\mp2(1+\epsilon k),\\
v_1&=k+\epsilon(3-\beta_1),v_2=-k+\epsilon(3-\beta_2).
\end{aligned}
\end{gathered}
\end{equation*}
The growth rate associated with each unstable eigenvalue is $\gamma_h=|\Omega\operatorname{Im}\mu|$. In contrast to the scalar problem, the coupled system supports two instability branches. Fig.~\ref{fig6} shows their evolution with $\epsilon$. At $\epsilon=0$, the spectrum reduces to that of the two-component focusing Manakov model~\cite{Liu2022,Chen2023MI}. At $\epsilon=1/4$, the first instability branch occupies a smaller region, whereas the second exhibits a broader instability region with larger gains. At $\epsilon=1/2$, both branches have zero exponential gain. At $\epsilon=3/4$, the first branch remains absent within the displayed parameter range, while the second occupies a broad instability region.

Expanding the roots of the characteristic equation near each zero of $\det\mathbf{M}$ reveals two types of poles of $\mathbf{M}^{-1}$. At the first, the MI gain approaches a finite limit. At the second, the imaginary parts of a complex conjugate pair of roots grow without bound and the MI gain diverges. We focus on this second case. For $\epsilon\ne0$, $k^{\mathrm c}\ne0$, $1-\epsilon^2(k^{\mathrm c})^2\ne0$, and $\nu_{\mathrm{AB}}^{\mathrm c}>0$, it gives $|k^{\mathrm{inf}}|=|k^{\mathrm c}|$ and $|\nu_p^{\mathrm{inf}}|=|\nu_{\mathrm{AB}}^{\mathrm c}|$. These conditions define four symmetric points in the full $(k,\Omega)$ plane. Red dots in Fig.~\ref{fig6} mark those within the plotted range. The coincidence of the MI and AB critical parameters shows that the correspondence between divergent MI gain and unbounded AB peak amplitude persists when the two fields are coupled.

\begin{figure}[t]
\centering
\includegraphics[width=\columnwidth]{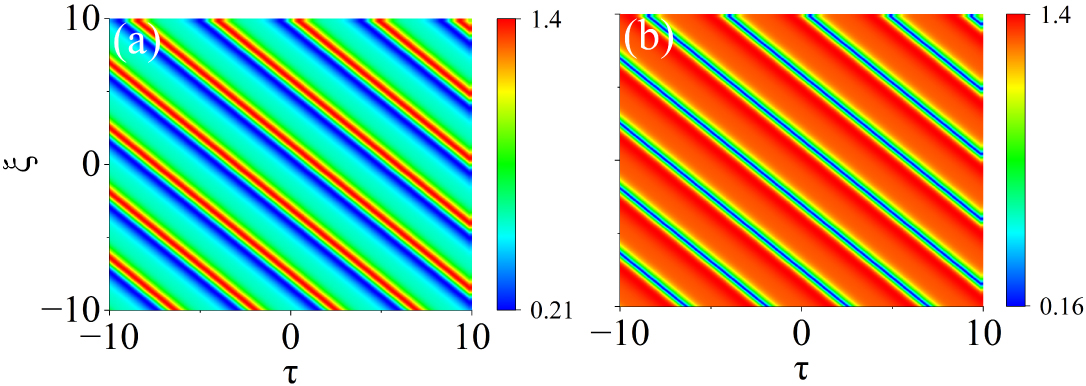}
\caption{
Periodic waves at $\epsilon=1/2$. Panels (a) and (b) show $|\psi_1|$ and $|\psi_2|$, respectively. Other parameters: $k=1$, $\lambda=\sqrt{2+2i}$.
}
\label{fig7}
\end{figure}

A further distinction from the scalar system is the simultaneous disappearance of exponential gain from both instability branches at $\epsilon=1/2$. For regular backgrounds with $k\ne\pm2$, substituting this value into Eq.~\eqref{eq:CFL_pencil} gives
\begin{equation}
\begin{aligned}
\nonumber\mu_1&=\frac{(\Omega-2)(\Omega-4)-k^2}{k^2-(\Omega-2)^2},\\
\mu_2&=\frac{(\Omega+2)(\Omega+4)-k^2}{k^2-(\Omega+2)^2},\\
\mu_3&=\mu_4=-1.
\end{aligned}
\label{eq:CFL_half_eigenvalues}
\end{equation}
All four eigenvalues are real wherever they remain finite, and hence both branches have zero exponential gain. This result coincides with the loss of propagation localization in the exact vector solution. For admissible spectral parameters, the spectral constraints yield $\mathcal{V}=0$, so that $\mathcal{T}=d$ and $\mathcal{X}=-4h(\tau+\xi)+\vartheta-\phi$. The envelope therefore depends on the traveling coordinate $\tau+\xi$ and forms a periodic wave, as illustrated in Fig.~\ref{fig7}.

\section{CONCLUSION}\label{conclusion}

We have identified a finite frequency singular limit of fundamental scalar ABs in the FL system. On a unit amplitude background with the critical carrier frequency, the peak amplitude grows without bound as a finite, nonzero modulation frequency is approached, while the background amplitude and temporal period remain finite. The exact solution and Fourier decomposition show that the peak effective energy and positive first order sideband amplitude diverge in the same limit, and linear stability analysis places the MI gain divergence at the same critical parameters. These quantities characterize nonlinear amplification and linear growth, respectively, but arise from a common critical spectral condition. As $\epsilon\to0$, both $|\kappa^{\mathrm c}|$ and $|\nu_{\mathrm{AB}}^{\mathrm c}|$ tend to infinity, and the singularity disappears in the NLSE limit.

Numerical simulations show that a weak harmonic modulation excites near critical scalar ABs with high fidelity. Within the instability interval, the breather frequency follows the imposed modulation frequency, which therefore selects the temporal period and attainable finite peak amplification. The propagation width of the breather tends to zero in the singular limit, precluding excitation of a finite-width breather at the critical point. In the CFL system, the same critical correspondence becomes component dependent: for equal background amplitudes and opposite carrier frequencies, one component becomes unbounded while the other approaches its background value, and reversing the sign of $k$ interchanges their roles. The two components also have distinct limiting phase and profile responses. At $\epsilon=1/2$, both MI branches instead have zero exponential gain on regular backgrounds, and the localized vector ABs become periodic waves.

\section*{Acknowledgments}
L.-C. Zhao was supported by the National Natural Science Foundation of China (Contract Nos. 12375005, 12235007, 12247103).
\begin{widetext}
	{\setlength{\abovedisplayskip}{5pt}%
		\setlength{\belowdisplayskip}{5pt}%
		\setlength{\jot}{2pt}%
		\begingroup

\appendix
\section{Darboux construction of Akhmediev breather solutions in the CFL system}\label{app:AB_solution}

Nonlinear optical propagation in a birefringent fiber is described here by the CFL system
\begin{subequations}
\label{eq:app_CFL}
\begin{align}
&iD_\tau\frac{\partial\psi_1}{\partial\xi}
+\frac{1}{2}\frac{\partial^2\psi_1}{\partial\tau^2}
+(2|\psi_1|^2+|\psi_2|^2)D_\tau\psi_1+\psi_1\psi_2^*D_\tau\psi_2=0,
\\
&iD_\tau\frac{\partial\psi_2}{\partial\xi}
+\frac{1}{2}\frac{\partial^2\psi_2}{\partial\tau^2}
+(2|\psi_2|^2+|\psi_1|^2)D_\tau\psi_2+\psi_2\psi_1^*D_\tau\psi_1=0,
\end{align}
\end{subequations}
where $D_\tau=1+i\epsilon\partial_\tau$, $\xi$ is the propagation coordinate, and $\tau$ is the retarded time. For $\epsilon\neq0$, we introduce the coordinate and gauge transformation~\cite{Ling2024}
\begin{equation}
\begin{aligned}
x=-\frac{\tau}{\epsilon}-\frac{\xi}{2\epsilon^2},t=-\frac{\xi}{2\epsilon^2},
\psi_j(\xi,\tau)
=\frac{1}{2\epsilon}e^{-i(x+t)}u_j(x,t),
j&=1,2.
\end{aligned}
\label{eq:app_coordinate_transformation}
\end{equation}
Substitution into Eq.~\eqref{eq:app_CFL} gives
\begin{subequations}
\label{eq:app_transformed_CFL}
\begin{align}
&u_{1,xt}+u_1
+i\left(|u_1|^2+\frac{1}{2}|u_2|^2\right)u_{1,x}
+\frac{i}{2}u_1u_2^*u_{2,x}=0,
\\
&u_{2,xt}+u_2
+i\left(|u_2|^2+\frac{1}{2}|u_1|^2\right)u_{2,x}
+\frac{i}{2}u_2u_1^*u_{1,x}=0.
\end{align}
\end{subequations}
To implement the Darboux transformation~\cite{RogersSchief2002}, let $\lambda\neq0$ be a complex spectral parameter and let $\boldsymbol{\Phi}(x,t;\lambda)$ be the associated three component eigenfunction. The corresponding $3\times3$ Lax pair is~\cite{Ling2018,Ling2024}
\begin{equation}
\boldsymbol{\Phi}_x=\mathbf{U}(\lambda)\boldsymbol{\Phi},
\qquad
\boldsymbol{\Phi}_t=\mathbf{V}(\lambda)\boldsymbol{\Phi},
\label{eq:app_Lax_pair}
\end{equation}
with
\begin{equation}
\begin{aligned}
\mathbf{U}(\lambda)
&=i\lambda^{-2}\boldsymbol{\Sigma}
+\lambda^{-1}\mathbf{Q}_x,
\\
\mathbf{V}(\lambda)
&=i\left[
\frac{\lambda^2}{4}\boldsymbol{\Sigma}
+\frac{1}{2}\boldsymbol{\Sigma}
\left(\mathbf{Q}^2-\lambda\mathbf{Q}\right)
\right],
\end{aligned}
\label{eq:app_Lax_matrices}
\end{equation}
where
\begin{equation}
\boldsymbol{\Sigma}
=\operatorname{diag}(1,-1,-1),
\qquad
\mathbf{Q}
=
\begin{pmatrix}
0&u_1^*&u_2^*\\
u_1&0&0\\
u_2&0&0
\end{pmatrix}.
\label{eq:app_potential_matrix}
\end{equation}
Here the asterisk denotes complex conjugation. The compatibility condition $\boldsymbol{\Phi}_{xt}=\boldsymbol{\Phi}_{tx}$, or equivalently $\mathbf{U}_t-\mathbf{V}_x+[\mathbf{U},\mathbf{V}]=0$, yields Eq.~\eqref{eq:app_transformed_CFL}. To construct vector ABs of Eq.~\eqref{eq:app_CFL} on unit-amplitude backgrounds with carrier frequencies $\kappa_j$, we take the following seed solution in the transformed coordinates
\begin{equation}
u_j^{(0)}
=2\epsilon\exp\left\{
i\left[
(1-\epsilon\kappa_j)x
-\left(
6\epsilon^2
+\frac{2\epsilon^2(1-\epsilon\kappa_\ell)-1}
{1-\epsilon\kappa_j}
\right)t
\right]
\right\},
\qquad
j,\ell\in\{1,2\},\quad \ell\neq j.
\label{eq:app_seed}
\end{equation}

With $\mathbf{S}=\operatorname{diag}(1,2\epsilon/u_1^{(0)},2\epsilon/u_2^{(0)})$, the gauge transformed eigenfunction satisfies $(\mathbf{S}\boldsymbol{\Phi})_x=\mathbf{U}_0(\mathbf{S}\boldsymbol{\Phi})$ and $(\mathbf{S}\boldsymbol{\Phi})_t=\mathbf{V}_0(\mathbf{S}\boldsymbol{\Phi})$, where
\begin{equation}
\begin{gathered}
\mathbf{U}_0
=i
\begin{pmatrix}
\dfrac{1}{\lambda^2}
&-\dfrac{2\epsilon(1-\epsilon\kappa_1)}{\lambda}
&-\dfrac{2\epsilon(1-\epsilon\kappa_2)}{\lambda}
\\[8pt]
\dfrac{2\epsilon(1-\epsilon\kappa_1)}{\lambda}
&-\dfrac{1}{\lambda^2}-1+\epsilon\kappa_1
&0
\\[8pt]
\dfrac{2\epsilon(1-\epsilon\kappa_2)}{\lambda}
&0
&-\dfrac{1}{\lambda^2}-1+\epsilon\kappa_2
\end{pmatrix},
\\[12pt]
\mathbf{V}_0
=
\frac{\lambda^2
\left[-i\mathbf{U}_0^2
+\bigl(2-\epsilon(\kappa_1+\kappa_2)\bigr)\mathbf{U}_0\right]}
{2(1-\epsilon\kappa_1)(1-\epsilon\kappa_2)}
+i\left[
\frac{\lambda^2}{4}
+\frac{
4\epsilon^2\bigl[2-\epsilon(\kappa_1+\kappa_2)\bigr]^2
-2+\epsilon(\kappa_1+\kappa_2)-\lambda^{-2}
}{
2(1-\epsilon\kappa_1)(1-\epsilon\kappa_2)
}
\right]\mathbf{I}_3.
\end{gathered}
\label{eq:app_U0_V0}
\end{equation}

Here $\mathbf{I}_3$ is the $3\times3$ identity matrix. Since $\mathbf{V}_0$ is a polynomial in $\mathbf{U}_0$, a matrix $\mathbf{D}$ that diagonalizes $\mathbf{U}_0$ also diagonalizes $\mathbf{V}_0$, giving
\begin{subequations}\label{dui}
\begin{align}
\left(\mathbf{D}^{-1}\mathbf{S}\boldsymbol{\Phi}\right)_x&=
\widetilde{\mathbf{U}}_d
\left(\mathbf{D}^{-1}\mathbf{S}\boldsymbol{\Phi}\right),\\
\left(\mathbf{D}^{-1}\mathbf{S}\boldsymbol{\Phi}\right)_t&=
\widetilde{\mathbf{V}}_d
\left(\mathbf{D}^{-1}\mathbf{S}\boldsymbol{\Phi}\right),
\end{align}
\end{subequations}
where $\widetilde{\mathbf{U}}_d=\mathbf{D}^{-1}\mathbf{U}_0\mathbf{D}$ and $\widetilde{\mathbf{V}}_d=\mathbf{D}^{-1}\mathbf{V}_0\mathbf{D}$. The original eigenfunction is $\boldsymbol{\Phi}=\mathbf{S}^{-1}\mathbf{D}\boldsymbol{\phi}$, and the columns of $\mathbf{D}$ solve
\begin{equation}
\mathbf{U}_0\boldsymbol{\chi}_\ell
=i\tau_\ell\boldsymbol{\chi}_\ell,
\qquad \ell=1,2,3.
\label{eq:app_spatial_eigenproblem}
\end{equation}
Here $i\tau_\ell$ and $\boldsymbol{\chi}_\ell$ are the eigenvalues and corresponding eigenvectors of $\mathbf{U}_0$. The three parameters $\tau_\ell$ satisfy
\begin{equation}
\lambda^2\tau_\ell-1
+\sum_{j=1}^{2}
\frac{4\epsilon^2(1-\epsilon\kappa_j)^2}
{\tau_\ell+\lambda^{-2}+1-\epsilon\kappa_j}
=0.
\label{eq:app_tau_characteristic}
\end{equation}
For three distinct roots with nonvanishing denominators, the matrix $\mathbf{D}$ is constructed from the corresponding eigenvectors. We choose
\begin{equation}
\mathbf{D}
=
\begin{pmatrix}
1&1&1
\\[8pt]
\dfrac{2\epsilon(1-\epsilon\kappa_1)}
{\lambda(\tau_1+\lambda^{-2}+1-\epsilon\kappa_1)}
&
\dfrac{2\epsilon(1-\epsilon\kappa_1)}
{\lambda(\tau_2+\lambda^{-2}+1-\epsilon\kappa_1)}
&
\dfrac{2\epsilon(1-\epsilon\kappa_1)}
{\lambda(\tau_3+\lambda^{-2}+1-\epsilon\kappa_1)}
\\[12pt]
\dfrac{2\epsilon(1-\epsilon\kappa_2)}
{\lambda(\tau_1+\lambda^{-2}+1-\epsilon\kappa_2)}
&
\dfrac{2\epsilon(1-\epsilon\kappa_2)}
{\lambda(\tau_2+\lambda^{-2}+1-\epsilon\kappa_2)}
&
\dfrac{2\epsilon(1-\epsilon\kappa_2)}
{\lambda(\tau_3+\lambda^{-2}+1-\epsilon\kappa_2)}
\end{pmatrix}.
\label{eq:app_D_matrix}
\end{equation}

Thus, the vector solution of Eq.~\eqref{dui} can be written as
\begin{equation}
\boldsymbol{\phi}
=
\begin{pmatrix}
\phi_1\\
\phi_2\\
\phi_3
\end{pmatrix}
=
\begin{pmatrix}
c_1\exp\!\left[i(\tau_1x+\omega_1t)\right]\\[4pt]
c_2\exp\!\left[i(\tau_2x+\omega_2t)\right]\\[4pt]
c_3\exp\!\left[i(\tau_3x+\omega_3t)\right]
\end{pmatrix},
\label{eq:app_diagonal_eigenfunction}
\end{equation}
where
\begin{equation}
\begin{aligned}
\omega_\ell
={}
\frac{
\lambda^2\tau_\ell
\bigl[\tau_\ell+2-\epsilon(\kappa_1+\kappa_2)\bigr]
}{
2(1-\epsilon\kappa_1)(1-\epsilon\kappa_2)
}
+\frac{\lambda^2}{4}
+
\frac{
4\epsilon^2\bigl[2-\epsilon(\kappa_1+\kappa_2)\bigr]^2
-2+\epsilon(\kappa_1+\kappa_2)-\lambda^{-2}
}{
2(1-\epsilon\kappa_1)(1-\epsilon\kappa_2)
},
\qquad \ell=1,2,3.
\end{aligned}
\label{eq:app_temporal_eigenvalues}
\end{equation}
For arbitrary $c_1,c_2,c_3\in\mathbb{C}$, the corresponding eigenfunction of the original Lax pair at $\lambda$ is
\begin{equation}
\boldsymbol{\Phi}
=
\begin{pmatrix}
\Phi_1\\
\Phi_2\\
\Phi_3
\end{pmatrix}
=
\begin{pmatrix}
\phi_1+\phi_2+\phi_3
\\[10pt]
\dfrac{(1-\epsilon\kappa_1)u_1^{(0)}}{\lambda}
\left[
\dfrac{\phi_1}{\tau_1+\lambda^{-2}+1-\epsilon\kappa_1}
+
\dfrac{\phi_2}{\tau_2+\lambda^{-2}+1-\epsilon\kappa_1}
+
\dfrac{\phi_3}{\tau_3+\lambda^{-2}+1-\epsilon\kappa_1}
\right]
\\[14pt]
\dfrac{(1-\epsilon\kappa_2)u_2^{(0)}}{\lambda}
\left[
\dfrac{\phi_1}{\tau_1+\lambda^{-2}+1-\epsilon\kappa_2}
+
\dfrac{\phi_2}{\tau_2+\lambda^{-2}+1-\epsilon\kappa_2}
+
\dfrac{\phi_3}{\tau_3+\lambda^{-2}+1-\epsilon\kappa_2}
\right]
\end{pmatrix}.
\label{eq:app_original_eigenfunction}
\end{equation}

We now construct a new solution by applying a onefold Darboux transformation~\cite{Zhang2017,Ling2018,Ling2024}:
\begin{subequations}
\label{eq:app_onefold_solution}
\begin{align}
u_1^{[1]}
&=u_1^{(0)}
+\frac{
(\lambda^{*2}-\lambda^2)\Phi_1^*\Phi_2
}{
\lambda|\Phi_1|^2
-\lambda^*(|\Phi_2|^2+|\Phi_3|^2)
},
\\[4pt]
u_2^{[1]}
&=u_2^{(0)}
+\frac{
(\lambda^{*2}-\lambda^2)\Phi_1^*\Phi_3
}{
\lambda|\Phi_1|^2
-\lambda^*(|\Phi_2|^2+|\Phi_3|^2)
}.
\end{align}
\end{subequations}
Here $\Phi_1,\Phi_2,\Phi_3$ are the components of the eigenfunction in Eq.~\eqref{eq:app_original_eigenfunction}. Applying the inverse coordinate and gauge transformation then gives the solution of the original CFL system:
\begin{equation}
\psi_j^{[1]}(\xi,\tau)
=
\frac{e^{-i(x+t)}}{2\epsilon}
\left[
u_j^{(0)}
+\frac{
(\lambda^{*2}-\lambda^2)\Phi_1^*\Phi_{j+1}
}{
\lambda|\Phi_1|^2
-\lambda^*(|\Phi_2|^2+|\Phi_3|^2)
}
\right],
\qquad j=1,2.
\label{eq:app_optical_Darboux_solution}
\end{equation}
Here $x=-\tau/\epsilon-\xi/(2\epsilon^2)$ and $t=-\xi/(2\epsilon^2)$. Three nonzero coefficients produce two independent relative exponential phases and, for suitable spectral parameters, a two breather interaction. A single breather is obtained by retaining only $c_j$ and $c_\ell$ ($j\neq\ell$); we set $c_j=c_\ell=1$ to fix the relative phase and localization origin. Periodicity in $\tau$ and localization along $\xi$ require
\begin{equation}
\operatorname{Im}\tau_j=\operatorname{Im}\tau_\ell,
\qquad
\operatorname{Re}\tau_j\neq\operatorname{Re}\tau_\ell,
\qquad
\operatorname{Im}(\omega_j-\omega_\ell)\neq0.
\label{eq:app_AB_conditions}
\end{equation}
Accordingly, we introduce $p=\tau_j+\lambda^{-2}$ and $q=\tau_\ell+\lambda^{-2}$ and parameterize the two retained roots as
\begin{equation}
p=m-h+ir,
\qquad
q=m+h+ir,
\qquad
m,h,r\in\mathbb{R},\quad h>0,\quad r\neq0.
\label{eq:app_AB_root_parameters}
\end{equation}
The equal imaginary parts and $h>0$ ensure temporal periodicity, while localization along $\xi$ requires $\operatorname{Im}(\omega_j-\omega_\ell)\neq0$, which for this family is equivalent to
\begin{equation}
4\epsilon^2-2\epsilon^3(\kappa_1+\kappa_2)\neq1.
\label{eq:app_AB_localization_condition}
\end{equation}
When equality holds, the real exponential part of the relative phase becomes independent of $\xi$, and the solution reduces to a traveling periodic wave rather than an AB.

Since $p$ and $q$ satisfy the characteristic equation at the same spectral parameter $\lambda$, subtracting their characteristic equations gives
\begin{equation}
\lambda^2
=
\sum_{s=1}^{2}
\frac{
4\epsilon^2(1-\epsilon\kappa_s)^2
}{
(p+1-\epsilon\kappa_s)(q+1-\epsilon\kappa_s)
},
\label{eq:app_AB_spectral_parameter}
\end{equation}
which is Eq.~\eqref{eq:CFL_AB_spectral_parameter}. Substituting Eq.~\eqref{eq:app_AB_spectral_parameter} into either characteristic equation then gives
\begin{equation}
\frac{
4\epsilon^2(1-\epsilon\kappa_1)^2
(p+q+1-\epsilon\kappa_1)
}{
(p+1-\epsilon\kappa_1)(q+1-\epsilon\kappa_1)
}
+
\frac{
4\epsilon^2(1-\epsilon\kappa_2)^2
(p+q+1-\epsilon\kappa_2)
}{
(p+1-\epsilon\kappa_2)(q+1-\epsilon\kappa_2)
}
=2.
\label{eq:app_AB_root_constraint}
\end{equation}

For the two modes retained in Eq.~\eqref{eq:app_diagonal_eigenfunction},
define their relative phase by $\Theta_{j\ell}=(\tau_j-\tau_\ell)x+(\omega_j-\omega_\ell)t$. Using $\tau_j-\tau_\ell=p-q=-2h$ and $\omega_j-\omega_\ell=(\tau_j-\tau_\ell)\mathcal{V}$, we obtain $\operatorname{Im}\Theta_{j\ell}=\mathcal{T}-d$ and $\operatorname{Re}\Theta_{j\ell}=-\mathcal{X}+\vartheta-\phi$. The ratios of the corresponding eigenvector components reduce to the component factors $G_j$ and $R_j$ defined in the main text. The modulus and phase of $R_j$ generate $\zeta_j$ and $\alpha_j$, while $G_j/|G_j|$ supplies the overall component phase. We set the constant phase contributed by $G_j/|G_j|$ to 1 in the main text. Combining the remaining exponential pairs produces the $\cosh$ and $\cos$ terms in Eq.~\eqref{eq:CFL_AB_factor}. Substituting these relations into Eq.~\eqref{eq:app_optical_Darboux_solution} and simplifying the resulting expression yields the vector AB solution presented in Eq.~\eqref{abb}.

\endgroup
} 
\end{widetext}

\end{document}